\documentclass[10pt,twocolumn]{article}
\usepackage[letterpaper,margin=.69in,top=.68in,bottom=.74in]{geometry}
\usepackage{amsmath,amssymb,amsthm,graphicx,xcolor,caption,titlesec,hyperref}
\definecolor{ink}{RGB}{19,73,96}
\hypersetup{colorlinks=true,urlcolor=ink,citecolor=ink,linkcolor=ink,pdftitle={Sharp energy limit on suppressing quantum revivals}}
\titleformat{\section}{\large\bfseries}{\thesection.}{.55em}{}
\titleformat{\subsection}{\normalsize\bfseries}{\thesubsection.}{.55em}{}
\renewcommand\thesection{\Roman{section}}
\renewcommand\thesubsection{\Alph{subsection}}

\newcommand{\R}{\operatorname{Re}}
\newcommand{\eps}{\varepsilon}
\newcommand{\dd}{\,d}
\newcommand{\E}{\mathbb E}
\titlespacing*{\section}{0pt}{9pt}{5pt}
\titlespacing*{\subsection}{0pt}{7pt}{4pt}
\begin{document}
\twocolumn[{\centering
{\LARGE\bfseries Sharp energy limit on suppressing quantum revivals\par}
\vspace{9pt}
{\large Yu-Hao Chen\textsuperscript{1,2,*} and Renata Wong\textsuperscript{2,3,4,\dag}\par}
\vspace{5pt}
{\footnotesize\textsuperscript{1}Department of Physics, National Taiwan University, Taipei, Taiwan ROC\\
\textsuperscript{2}Department of Artificial Intelligence, Chang Gung University, Taoyuan, Taiwan ROC\\
\textsuperscript{3}Department of Neurology, Chang Gung Memorial Hospital, Keelung, Taiwan ROC\\
\textsuperscript{4}Artificial Intelligence Research Center, Chang Gung University, Taoyuan, Taiwan ROC\\[2pt]
\textsuperscript{*}d13222001@ntu.edu.tw\quad \textsuperscript{\dag}Corresponding author: renata.wong@cgu.edu.tw\par}
\vspace{11pt}
\begin{minipage}{.94\textwidth}\small
\textbf{Abstract.}
A quantum state that becomes orthogonal to its initial state at time $\tau$ can later return to it. We ask how much energy is needed to keep the survival probability small until time $T$. For mean excitation energy $\mathcal E$ and $x=\mathcal E\tau/\hbar$, a Boixo-Knill-Somma bound implies the largest survival probability cannot fall faster than $e^{-\pi x}$. We extend this bound to orthogonal states and construct a distribution reaching this decay, so the bound is asymptotically sharp.
\end{minipage}\par\vspace{8pt}
\begin{minipage}{.94\textwidth}\small\noindent\textbf{Keywords:} quantum speed limits, survival probability, quantum revivals, phase randomization, energy-time trade-offs, spectral design
\end{minipage}\par\vspace{14pt}}]
\section{Introduction}
A spin that precesses in a static field reaches the state orthogonal to its start after half a turn. By the Margolus-Levitin bound, no system with the same mean excitation energy can reach an orthogonal state faster \cite{ml,lt}. After a full turn, however, the spin is back where it started. A measurement made then cannot tell the two states apart.

Suppose a system evolves freely for a time known only to lie in some interval, and a single measurement then tests whether it is still in its initial state. The probability of the answer ``yes'' is the survival probability. Because the delay is unknown, one brief revival anywhere in the interval is enough for the evolved state to be mistaken for the initial one, even if the time-averaged survival probability is small. We ask what energy is needed to keep the survival probability small at every time in the interval.

This guarantee is needed in several tasks. A quantum clock read at an unexpected moment must not be mistaken for its initial state \cite{clock}. In phase randomization, a system evolves for a random time so that unwanted coherences between energy levels average away, at a cost set by the mean evolution time \cite{bks,cr}.

Quantum speed limits bound how soon a state can first become orthogonal to its start, either through the mean energy \cite{ml,lt} or through the width of a bounded spectrum \cite{ness}. We ask the complementary question of how long the state can then stay away. Recurrence bounds address the reverse question and show how soon a finite system must come back \cite{riddell,ko,gupta}. Our results concern families of systems whose energy grows, so they are consistent with limits on long-time decay for a fixed Hamiltonian \cite{facchi}. The closest prior result is Theorem~3 of Boixo, Knill and Somma \cite{bks}, which bounds the coherence left after evolution for a random nonnegative time. Exchanging time and energy turns this result into a lower bound on the largest survival probability. Boixo, Knill and Somma called the bound optimal because a shifted Gaussian achieves the same scaling, but whether the constant $\pi$ in the exponent can be reached has, as far as we know, remained open. Mathematically, the question is how small the characteristic function of a nonnegative random variable with fixed mean can stay away from the origin, a problem close to the classical theory of Paley-Wiener logarithmic integrals \cite{pw,koosis}. We make four contributions. First, we extend the Boixo-Knill-Somma bound \cite{bks} on the peak survival probability to any finite time interval and to states that must be orthogonal to their start at time $\tau$ [Eq.~\eqref{bound}]. Second, we construct a positive energy distribution whose peak decays as $e^{-\pi x}$ to leading order in the exponent, where $x$ is the mean excitation energy in units of $\hbar/\tau$ [Eq.~\eqref{sharp}]. The constant $\pi$ is therefore reached, and optimal phase randomization is cheaper than the shifted Gaussian by a factor that approaches $\pi$ at high precision. Third, we find the minimum number of energy levels the initial state must populate [Eq.~\eqref{dimension}]. Fourth, we give the limits set by spectral width, circuit depth and calibration errors [Eqs.~\eqref{width} and \eqref{precisionlaw}], illustrated with a 48-spin example.

\section{Survival probability and the occupied spectrum}
\subsection{A single measurement at an unknown delay}
Let $|\psi\rangle$ be the normalized initial state of a system with time-independent Hamiltonian $H$ and ground-state energy $E_0$. The mean excitation energy is $\mathcal E=\langle H\rangle_\psi-E_0$. Measuring energy from the lowest occupied level instead of $E_0$ only strengthens the lower bounds. The system evolves freely under $H$, and the evolved state $e^{-iH\tau/\hbar}|\psi\rangle$ must be orthogonal to $|\psi\rangle$ at a prescribed time $\tau>0$. We measure times in units of $\tau$ and energies in units of $\hbar/\tau$, where $\hbar$ is the reduced Planck constant.

The excitation operator is then $Y=(H-E_0I)\tau/\hbar$, where $I$ is the identity. Measuring $Y$ in $|\psi\rangle$ gives a random energy with distribution $\mu$ (the spectral measure of $|\psi\rangle$). A degenerate level receives the combined population of its eigenspace. We write $\E$ for an average over $\mu$, so $x=\E Y=\mathcal E\tau/\hbar$. The survival amplitude is the overlap of the evolved state with $|\psi\rangle$. Dropping the common phase from $E_0$, the survival amplitude and the survival probability are
\begin{equation}
 G(t)=\int_0^\infty e^{-ity}\,\dd\mu(y),\qquad p(t)=|G(t)|^2.
\end{equation}
Here $t$ is the delay in units of $\tau$ and $y$ runs over the excitation energies. Each energy contributes a rotating phase weighted by its population.

Let $T>\tau$ be the latest possible delay and $B=T/\tau$, so the window of possible delays is $1\le t\le B$. Orthogonality at $\tau$ reads $G(1)=0$, and earlier zeros are allowed. The peak of one distribution and the best achievable peak at mean $x$ are
\begin{align}
 \eps_B(\mu)&=\sup_{1\le t\le B}p(t),\\
 \eps_B^*(x)&=\inf_{\mu:\,\E Y=x,\,G(1)=0}\eps_B(\mu).
\end{align}
The infimum runs over all distributions on nonnegative energies with mean $x$ and $G(1)=0$. Setting $B=\infty$ includes all later times. We call $-\log\eps_B/x$ the suppression rate per unit of mean energy.

The orthogonality condition $G(1)=0$ plays three roles. First, the orthogonality condition gives the time unit a physical meaning. The window opens at the first moment when the state is certainly distinguishable from its start, and the energy $x$ is measured against that moment. Second, the orthogonality condition links the problem to speed limits. The Margolus-Levitin bound asks how soon a state can reach an orthogonal state. We ask how long the state can stay away from its start after reaching an orthogonal state. Third, the orthogonality condition is not free. The condition uses at least $\pi$ of the energy budget defined in Eq.~\eqref{integral} below, and the setting of Boixo, Knill and Somma \cite{bks} has no such condition. Reaching the optimal rate under this constraint is therefore a stronger statement than their bound alone.

\subsection{Three spin spectra at the same mean energy}
Take $m$ identical registers of $n$ noninteracting spins. In each register, spin $j$ has ground and excited states $|0\rangle$ and $|1\rangle$ separated by a gap $g_j$. If every spin starts in $(|0\rangle+|1\rangle)/\sqrt2$, the single-spin survival probabilities multiply:
\begin{equation}\label{spin}
 p(t)=\left[\prod_{j=1}^n\cos^2(g_jt/2)\right]^m,\qquad
 x=\frac m2\sum_{j=1}^n g_j .
\end{equation}
In the dyadic design each gap is half the one before, $g_j=2\pi/2^j$, hence the name dyadic. One register then works like a binary counter, with $D=2^n$ equally spaced and equally likely energies. Summing the phases of these energies gives the normalized Fej\'er kernel \cite{katznelson},
\begin{equation}\label{clock}
 p(t)=K_D(t)^m,\qquad K_D(t)=
 \left[\frac{\sin(\pi t)}{D\sin(\pi t/D)}\right]^2 ,
\end{equation}
with $K_D=1$ at multiples of $D$ by continuity. The function $K_D$ vanishes at the integers $1,\ldots,D-1$ but has small peaks between them. Sampling only at integer times would miss every peak.
\begin{figure}[!htb]
\centering\includegraphics[width=\linewidth]{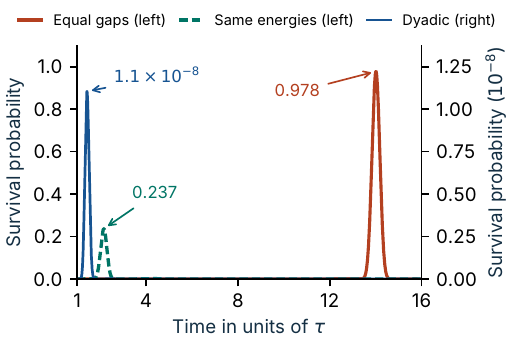}
\caption{Survival probability of a 48-spin system (six identical 8-spin registers), computed from Eq.~\eqref{spin} for three choices of spin gaps with equal mean energy, spectral width and orthogonality time. The second control occupies the same energies as the dyadic design.}
\label{comparison}
\end{figure}
For six registers of eight spins, the largest dyadic survival probability on $[1,16]$ is $1.10508\times10^{-8}$, at $t\simeq1.43030$. As a first control, we try the obvious alternative. We keep the largest gap at $\pi$, which fixes the orthogonality time, and share the remaining gap sum equally among the other seven spins. The phases of these seven spins nearly realign near $t=14$, and the survival probability peaks at $0.978061$ at $t\simeq14.0136$ (Fig.~\ref{comparison}). Both designs have $x=6\pi(255/256)$.

The control occupies 301 energies and the dyadic design 1531. To test whether the larger number of occupied energies explains the difference, a second control (dashed curve in Fig.~\ref{comparison}) uses the gaps $(1,2,3,4,5,6,106,128)$ in units of $2\pi/256$. This second control occupies exactly the 1531 dyadic energies (Sec.~S1 of the Supplemental Material, hereafter SM \cite{sm}). Even so, its survival probability peaks at $0.236767$ at $t\simeq2.16334$, more than seven orders of magnitude above the dyadic peak. The two designs differ only in how the population is spread over the same levels.

\section{The optimal energy exponent}
\subsection{The cost of the orthogonality condition}
The smallest mean energy that allows $G(1)=0$ is $x=\pi/2$. This minimum requires equal populations at $0$ and $\pi$ \cite{lt}, and this two-level state revives fully at $t=2$. At any feasible mean energy we prove (SM Sec.~S2)
\begin{equation}\label{bound}
 \eps_B^*(x)\ge\exp\!\left[-\frac{\pi(x-1)}{1-1/B}\right],
\end{equation}
with $1/B=0$ for an infinite window. For example, a peak below $10^{-6}$ out to $16\tau$ requires at least $5.12\,\hbar/\tau$ of mean excitation energy. The bound is not tight at finite energy, since a Kaiser window (Sec.~\ref{local}), the best design we have found, is guaranteed by Eq.~\eqref{kaiserbound} to reach this target at $8.91\,\hbar/\tau$. If the dip at $\tau$ is only known to obey the same threshold, Eq.~\eqref{bound} still holds up to a correction that vanishes as this threshold goes to zero (SM Sec.~S5).

\textit{Proof sketch.} The bound combines two facts. First, because energies are nonnegative, the Laplace transform of $\mu$ is bounded in the right half-plane. The argument of Ref.~\cite{bks} then limits a weighted ``budget'' for staying away from the initial state,
\begin{equation}\label{integral}
 \int_0^\infty \frac{-\log p(t)}{t^2}\,\dd t\le\pi x .
\end{equation}
Second, the states at times zero and one are orthogonal, so $p(t)+p(1-t)\le1$. This inequality forces the interval $(0,1)$ to use at least $\pi$ of the budget. The window $[1,B]$ uses at least $(1-1/B)\log(1/\eps_B)$, which gives Eq.~\eqref{bound}.
\begin{figure*}[t]
\centering\includegraphics[width=.94\textwidth]{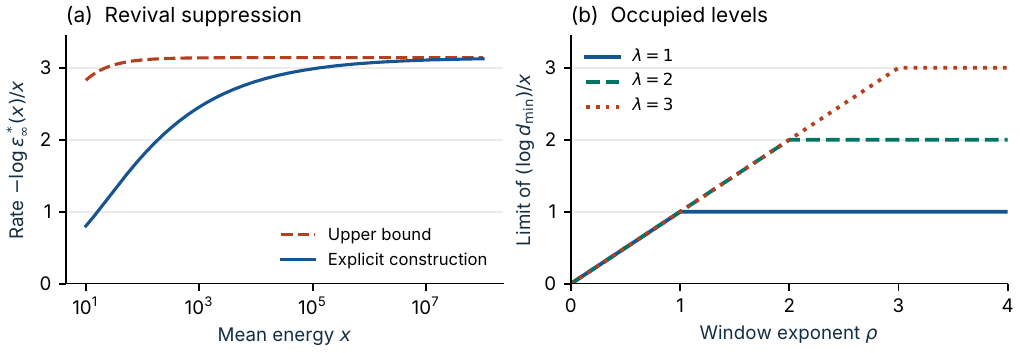}
\caption{Energy and level requirements. (a) The optimal all-time rate lies between the explicit construction and the upper bound of Eq.~\eqref{bound}. (b) Limit from Eq.~\eqref{dimension}, with $B=e^{\rho x}$ and target probability $e^{-\lambda x}$.}
\label{rates}
\end{figure*}
\subsection{A positive distribution attaining the leading rate}
Without the orthogonality condition, Theorem 3 of Ref.~\cite{bks} bounds the largest survival amplitude $|G(t)|$ for $t\ge1$ from below by $e^{-\pi x/2}$. Squaring gives the all-time bound $e^{-\pi x}$ on $p(t)$. We prove (SM Sec.~S3) that the rate $\pi$ is reached even with the orthogonality condition:
\begin{equation}\label{sharp}
 \lim_{x\to\infty}\frac{-\log\eps_{B(x)}^*(x)}{x}=\pi
 \quad\text{whenever } B(x)\to\infty .
\end{equation}

\textit{Proof sketch.} Eq.~\eqref{bound} gives $-\log\eps_B^*(x)/x\le\pi(1-1/x)/(1-1/B)$, which tends to $\pi$ as $x,B\to\infty$. So $\pi$ is an upper limit. For the matching lower limit we construct a distribution with two independent parts. A two-level system with equal weights at $0$ and $\pi$ enforces the orthogonality condition at a mean cost of $\pi/2$. A continuous energy then suppresses later revivals. The Laplace transform $F(z)$ of this continuous distribution, defined for $\R z\ge0$, has three parameters. The values of $b>0$ and $c>0$ set the width and location of a transition in time, and $\zeta\ge0$ sets the attenuation:
\begin{equation}\label{laplace}
 F(z)=\frac{b}{b+z}
 \exp\!\left\{-\zeta\left[\arctan\frac{b+z}{c}
                   -\arctan\frac bc\right]\right\}.
\end{equation}
At $z=it$ and small $b$, the real part of the first arctangent rises sharply near $|t|=c$. Choosing $c$ just below one places this switch just before the window opens.

SM Section~S3 shows that $F$ comes from a nonnegative density. The proof writes the density in terms of an oscillating function whose negative lobes are each smaller than the preceding positive lobe. For large $x$ we set $b=x^{-2/3}$ and $c=1-x^{-1/3}$, and $\zeta$ follows from $x=\pi/2+1/b+\zeta c/(c^2+b^2)$. Because the two parts are independent (a product state of two uncoupled subsystems), the amplitude factorizes, and
\[
 G(t)=\tfrac12(1+e^{-i\pi t})F(it),\qquad
 \eps_\infty\le e^{-\pi x+O(x^{2/3})}.
\]
This correction is sublinear in $x$ and leaves the limiting rate unchanged [Fig.~\ref{rates}(a)].

The result also fixes the cost of randomizing a phase. Let $S\ge0$ be a random evolution time, $\omega$ an angular frequency and $\eta$ the target coherence. We require $|\E e^{-i\omega S}|\le\eta$ for all $|\omega|$ at or above a cutoff $\Omega>0$. With $Y=\Omega S$ as the energy of Sec.~II\,A, the requirement becomes $|G(t)|\le\eta$ for $t\ge1$, so the minimum mean duration is $(2+o(1))\log(1/\eta)/(\pi\Omega)$ as $\eta\to0$. Reference~\cite{bks} used a Gaussian shifted to positive times. Even with the width and nonnegative shift of the Gaussian optimized, this schedule needs a mean duration of $(2+o(1))\log(1/\eta)/\Omega$, larger by a factor that approaches $\pi$ (SM Sec.~S3.2). At $\eta=10^{-6}$ the Gaussian schedule needs $25.2/\Omega$. The continuous distribution of Eq.~\eqref{laplace} alone needs $19.5/\Omega$, a schedule with the Kaiser distribution of Sec.~\ref{local} needs $17.4/\Omega$, and by the bound of Ref.~\cite{bks}, no schedule can go below $2\log(1/\eta)/(\pi\Omega)\approx8.8/\Omega$. The factor $\pi$ is therefore reached only as $\eta\to0$.

\section{Finite spectra and local realizations}\label{local}
\subsection{How many energies must be occupied?}
The phases of any fixed finite spectrum eventually realign, so the spectrum must change with $x$. Let the window grow as $B=e^{\rho x}$ with $\rho>0$, and let the target be $p_{\rm tar}=e^{-\lambda x}$ with $0<\lambda<\pi$. Write $d$ for the number of occupied energies. Among designs with mean $x$, $G(1)=0$ and $\eps_B\le p_{\rm tar}$, the minimum count satisfies
\begin{equation}\label{dimension}
 \lim_{x\to\infty}\frac{\log d_{\min}}{x}=\min(\rho,\lambda).
\end{equation}

The two exponents compete for a simple reason. Consider the $M=\lfloor B\rfloor+1$ evolved states $|\psi_k\rangle=e^{-iHk\tau/\hbar}|\psi\rangle$ at the integer delays $k=0,1,\ldots,\lfloor B\rfloor$. All of them lie in the span of the components of $|\psi\rangle$ in the $d$ occupied energies. For $k<l$, the squared overlap of $|\psi_k\rangle$ and $|\psi_l\rangle$ is $p(l-k)\le\eps_B$, because $l-k$ lies in the window $[1,B]$. A rank bound \cite{welch} gives
\begin{equation}\label{welch}
 d\ge\frac{M}{1+(M-1)\eps_B}.
\end{equation}
For $M\eps_B\ll1$ each state needs nearly its own dimension. For $M\eps_B\gg1$ the bound scales as $1/\eps_B$.

Two constructions reach these limits (SM Sec.~S4). For shorter windows, matching moments of the continuous distribution needs $O(Bx^{5/3})$ levels. For longer windows, we average random distributions on at most four energies that keep the normalization, the mean and the orthogonality condition. This second construction needs $O(xe^{\lambda x})$ levels. The dyadic registers already reach the exponent for $\rho\le\lambda$ below their limiting rate of about $0.972$ (SM Sec.~S1).
\begin{figure*}[t]
\centering\includegraphics[width=.95\textwidth]{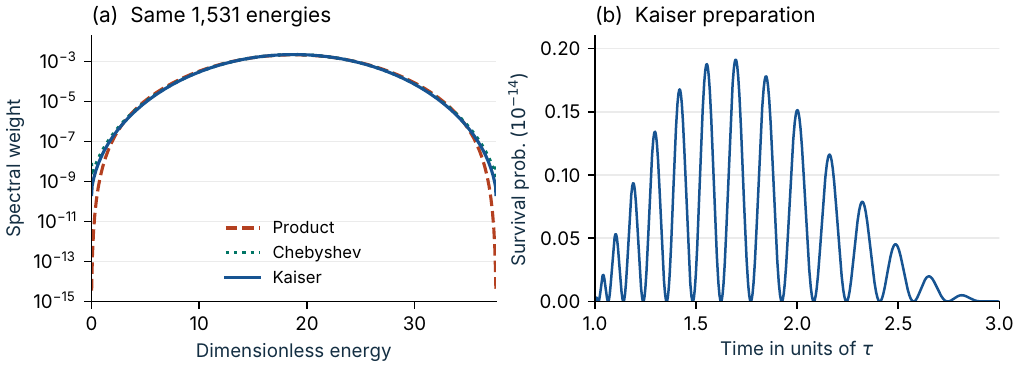}
\caption{Three preparations of the same 48 spins on one energy grid. (a) The two correlated preparations put more weight near the mean than the product state. (b) The peak of the Kaiser preparation over the full window $[1,16]$ lies near $t=1.7$, so only $[1,3]$ is shown.}
\label{localfig}
\end{figure*}
\subsection{Spectral width and the role of correlations}
Let the spectral width $W$ be the spread between the highest and lowest occupied energies. Bounding the growth of $G$ at complex times, after removing a common phase, gives (SM Sec.~S7.1)
\begin{equation}\label{width}
 -\log\eps_B\le\frac{\pi W}{2\arccos(1/B)}.
\end{equation}
For $W\le wx$ with fixed $0<w\le2$, the optimal limiting rate as $B\to\infty$ is exactly $w$. A Kaiser window \cite{kaiser,greenaway} reaches this rate, together with the two-level system for the orthogonality condition. Splitting each continuous weight between neighboring grid points keeps the mean. The new amplitude is a weighted average of shifted copies of the old one. A grid whose revival period exceeds $B+1$ keeps all copies small (SM Secs.~S7 and S8).

For the 48 spins, we give one basis vector at each energy the square root of its probability as amplitude. The resulting state is entangled and has 1531 nonzero components, whereas a product state would have a power of two. With $a=x-\pi/2$ the mean of the continuous part, the Kaiser preparation satisfies, for the peak $\eps_{16}$ on $[1,16]$,
\begin{equation}\label{kaiserbound}
 \eps_{16}\le\frac{1}{[(1+2/\pi)^2-1]\sinh^2 a}
 <2.71\times10^{-15}.
\end{equation}
The computed peak is $1.91\times10^{-15}$ [Fig.~\ref{localfig}(b)]. A Dolph-Chebyshev window \cite{dolph} with its first zero at one lowers the peak to $2.24\times10^{-16}$. On this grid that design is optimal over $[1,255]$. The first peak of the Dolph-Chebyshev design lies in $[1,16]$, but optimality over the shorter window remains open (SM Sec.~S9).

\subsection{Field strength and circuit depth}
A further limit applies at any fixed ratio $W/x$. Bounded spectral width stops the amplitude from falling abruptly just before the window opens. An exponentially small peak therefore needs suppression over an earlier interval of fixed length, which uses part of the budget in Eq.~\eqref{integral}. The limiting rate stays strictly below $\pi$ whenever $W=O(x)$ (SM Sec.~S7).

For $N$ spins with $O(N)$ bounded terms, the spectral width is $O(N)$ even if the terms do not commute. Reaching $\pi$ thus requires $N/x\to\infty$. When $N/x\to\infty$, single-spin fields and a correlated input suffice. The integer and fractional parts of the energy, in units of $2\pi$, are stored in separate groups of spins. A one-hot encoding of the fractional digits \cite{sawaya} keeps every gap in $[\pi,2\pi]$, although some fields must still differ by order $1/B$ (SM Sec.~S8).

Circuit depth is a separate limit. Suppose the Hamiltonian is a sum of positive semidefinite terms with a common zero-energy ground state, so that the Hamiltonian is frustration-free. Each term has bounded norm, acts on a few spins and overlaps few others. A fixed number of gate layers on a product state then leaves the rate strictly below $\pi$ (SM Sec.~S7, \cite{anshu,wild}). With gates on at most $n_{\rm gate}\ge2$ spins, coming within $O(x^{-\alpha})$ of $\pi$, for any fixed $\alpha>0$, needs at least $\alpha\log x/(2\log n_{\rm gate})-O(1)$ layers. Section~S8 of the SM gives a construction with polynomially many gates. Whether the depth bound is tight is open.

\section{Discussion}
A state with mean excitation energy $x$ that must be orthogonal to its start at time $\tau$ cannot keep its survival probability below $e^{-\pi x}$ over a long window. Our construction approaches this limit as $x$ grows. The End Matter gives the required calibration accuracy and a measurement protocol.

In the spin example, the largest gap sets the orthogonality time, and the spread of the other gaps decides whether the spin phases realign later. The number of occupied energies can grow exponentially in $x$ while the number of spins grows only polynomially, so the real cost lies in preparing and measuring the state. Correlated states give the smallest peaks, but product states are much easier to test.

Two questions remain open. What is the best rate when the spectral width exceeds $2x$? How small can fixed-depth circuits make the peak when the interaction terms share no common ground state? Finally, a small survival probability shows only that the state differs from its start, not that entropy is produced.

\section*{Data and code availability}
The code and the Supplemental Material \cite{sm} are available at \url{https://github.com/plain12356/suppressing-quantum-revivals}.

\section*{Acknowledgments}
This work was supported by the National Science and Technology Council (Taiwan) under grant NSTC 114-2112-M-182-002-MY3 and by Chang Gung Memorial Hospital under grant BMRPL94.

\section*{Use of artificial intelligence}
Claude was used for literature search and editing for readability. The authors take full responsibility for the content.

\section*{End Matter}
\subsection*{Static errors in the Hamiltonian and input}
Calibration errors can create a common period even when the ideal gaps have none. If each gap may be off by up to $\pi/B$, rounding every gap to the nearest multiple of $2\pi/B$ gives an exact revival at $B$.

The tolerance per gap must therefore be below $\pi/B$, and the actual tolerance is much smaller. An error in one spin's field usually shifts many levels together. As a simpler worst case, we let each occupied energy shift independently by up to $h$ at fixed eigenvectors. Consider finite designs with nominal mean $x$ and $G(1)=0$. Let $h_*$ be the largest $h$ for which one of these designs keeps $\eps_B\le p_{\rm tar}$ for every shift pattern. In the regime of Eq.~\eqref{dimension},
\begin{equation}\label{precisionlaw}
 h_*=(\pi/2+o(1))e^{-(\rho+\lambda/2)x}.
\end{equation}
In physical units the tolerance is $\pi\hbar\sqrt{p_{\rm tar}}/(2T)$ to leading order. The factor $T$ comes from accumulated phase. The square root reflects that errors add in amplitude. The coefficient follows from rotating each phase toward a common direction and averaging how much each phase rotation increases the survival amplitude. Spectra that keep $|G|$ small over the longer window $[1,2\lceil x\rceil B]$ attain this tolerance (SM Sec.~S6).

We also allow errors in the initial pure state. Let $\delta$ bound the trace distance between the actual and nominal inputs. The survival measurement projects onto the actual input. For each design, take the largest survival amplitude over all delays and allowed errors. Let $R_x$ be the infimum of this worst-case amplitude over finite designs of mean $x$ with the orthogonality condition. With target amplitude $\gamma=\sqrt{p_{\rm tar}}$ and $\delta,Bh=O(\gamma)$,
\begin{equation}
 R_x=\sqrt2\,\delta+\frac{2}{\pi}Bh+o(\gamma).
\end{equation}
The two errors add because both can raise the same projected amplitude (SM Sec.~S10). For the 48-spin Kaiser state with $h=0$, a conservative bound gives $\eps_{16}<10^{-12}$ if $\delta\le4.7\times10^{-7}$.

\subsection*{A test for product dynamics}
Certifying the dyadic peak of about $10^{-8}$ at a single delay directly takes about $3\times10^8$ trials with no detected revival, at 95\% confidence. The dyadic system permits a cheaper test because its spins evolve independently. On each of four time intervals we measure four spins per register. A full revival requires every measured block to revive. Product evolution lets us multiply the six block probabilities. A bound on the curvature of the block probabilities controls the times between samples.

We simulated relative gap errors up to $0.5\%$ and population imbalances up to $0.02$ per spin. Reading all registers in parallel, with 33,000 preparations at each of 100 settings, gave a simultaneous 95\% upper limit of $1.28\times10^{-7}$ on the full peak, rounded up (SM Sec.~S11). The bound is about ten times the ideal peak but holds at all delays in the window, using $3.3\times10^6$ preparations. The inference assumes calibrated projections and controlled correlations. This test does not apply to the entangled states in Fig.~\ref{localfig}, whose peaks are guaranteed by Eq.~\eqref{kaiserbound} and SM Sec.~S9 instead.
\end{document}